\documentclass[journal]{IEEEtran}\usepackage{lineno}
\usepackage[nocompress]{cite}
\usepackage{algorithm}
\usepackage{algpseudocode}
\usepackage{amsmath}
\usepackage{amssymb}
\usepackage{amsthm}
\usepackage{mathtools}
\usepackage{pifont}
\usepackage{setspace}
\usepackage{threeparttable,booktabs}
\usepackage{caption}
\usepackage{graphicx}
\usepackage{subcaption}
\usepackage{newtxtext,newtxmath}
\usepackage{booktabs}
\usepackage{threeparttable}
\usepackage[table]{xcolor}
\usepackage{comment}
\usepackage{multirow}
\usepackage[T1]{fontenc}
\usepackage[utf8]{inputenc}
\usepackage{amsmath, amssymb, amsfonts}
\usepackage{newtxtext, newtxmath}
\usepackage{graphicx}
\usepackage[export]{adjustbox}
\usepackage{url}
\usepackage{algorithm}
\usepackage{algorithmicx}
\usepackage{algpseudocode}
\usepackage{amsthm}

\newtheorem{lemma}{Lemma}

\begin{document}

\title{EATS: Energy-Aware Tile Selection for Intermittent Inference}

\author{Chin-Fu Kuo, Yu-Yi Chu, Kenny Gunawan Tjakrawinata and Ya-Shu Chen}


\maketitle

\begin{abstract}
In intermittent inference, an atomic section makes no progress if it cannot finish within one active window. Depth-first inference reduces checkpoint traffic, but each tile must complete atomically. Large tiles reduce NVM overhead but may become infeasible under weak power, while small tiles incur more NVM accesses. EATS models expected tile latency and derives a feasibility condition for tile completion. EATS proposes lightweight runtime selection with admission control, using an energy-independent offline reduction that preserves the optimal configuration. We implement EATS on a real energy-harvesting platform, improving inference throughput by 33\% over a fixed-tile configuration and by 100\% over DynBal.
\end{abstract}


\vspace{-1em}
\section{Introduction}
\label{sec:Introduction}

With the rapid development of edge computing, an increasing number of deep neural network (DNN) models are being deployed on edge devices to preserve data privacy and reduce latency. Energy-harvesting (EH) devices further remove the need for batteries by harvesting ambient energy from sources such as solar, thermal, and radio frequency (RF) waves~\cite{Solar_2016}. This enables long-term deployment in hard-to-reach environments, including underground pipelines, underwater sensing, and wildlife monitoring~\cite{Wildlife_Monitoring}.

Running DNN inference on EH devices, however, is difficult because weak and unstable harvested power causes frequent power failures. Intermittent systems preserve execution progress in non-volatile memory (NVM) and resume after power is restored. Existing approaches preserve progress at different granularities, such as loop iterations~\cite{SONIC}, atomic logs~\cite{Lupe}, or contiguous DMA regions~\cite{JAPARI}. Other approaches reduce the required computation through early exits~\cite{HarvNet}.

However, the granularity of progress preservation dictates more than just checkpoint overhead. Because computation between checkpoints forms an atomic section, if it cannot finish within an active power window, its work is lost after every power failure and must be repeated. The system makes progress only when the execution time of the atomic section is compatible with the available active window. This makes execution granularity a feasibility constraint under intermittent power.

This issue becomes particularly important for CNNs with inverted residual blocks, such as MobileNetV2 and EfficientNet. These blocks first expand the number of feature-map channels and then project them back to a lower dimension. The expanded intermediate feature maps can introduce substantial checkpoint traffic in intermittent systems. Depth-first inference reduces this traffic by processing a small tile across the layers of a block before moving to the next tile. However, it also makes the tile an atomic execution unit.

As a result, tile size determines both NVM overhead and execution feasibility. A larger tile improves data reuse and reduces NVM accesses, but requires a longer uninterrupted active window. A smaller tile is easier to complete under weak harvested power, but increases the frequency of NVM accesses. Task-based systems avoid non-terminating atomic sections by splitting or coalescing tasks~\cite{Alpaca}, but they do not capture the data-reuse cost that tile size imposes on CNN inference. Existing tiling approaches~\cite{DynBal} optimize tile configurations mainly for execution and memory overhead. They do not explicitly account for whether an atomic tile can complete under the observed active-window distribution in energy-harvesting environments.

\begin{figure}[t]
\centering
\includegraphics[width=1\columnwidth]{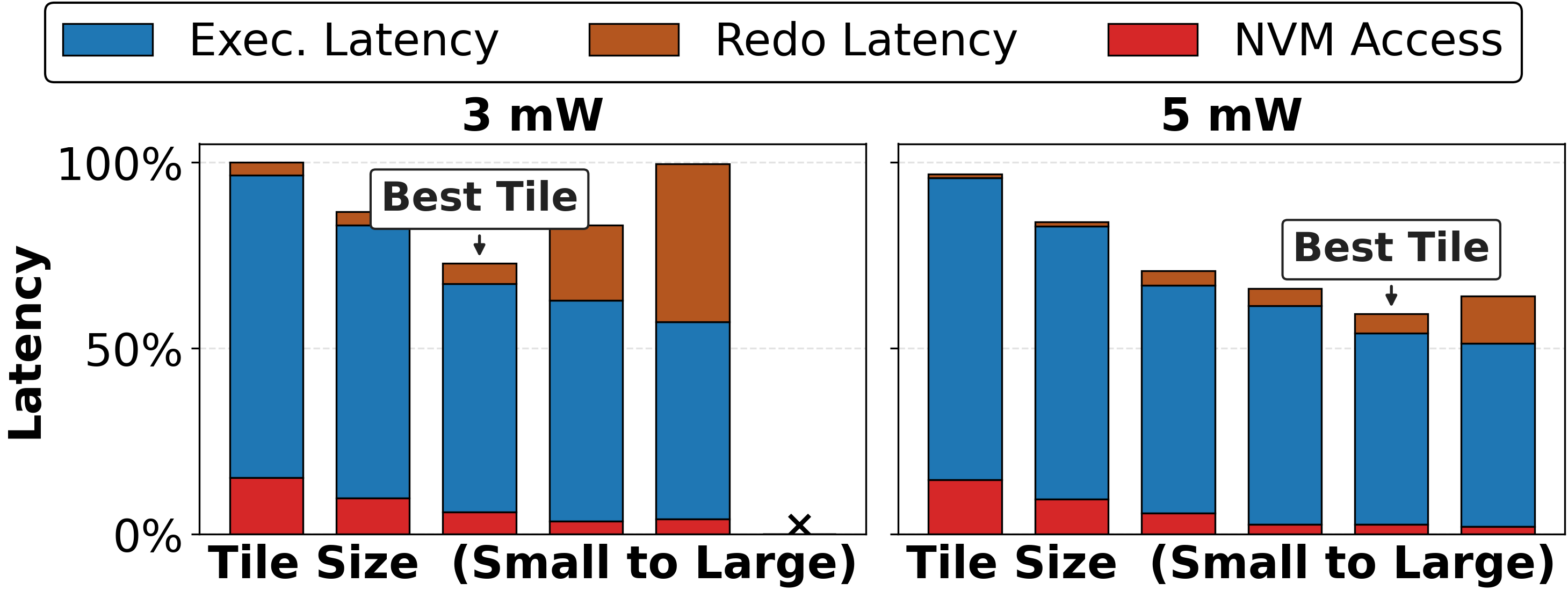}
\caption{Block latency under intermittent power}
\label{fig:research_motivation1}
\vspace{-1em}
\end{figure}

Fig.~\ref{fig:research_motivation1} illustrates this trade-off with an inverted residual block executed on different tile sizes under two different power conditions, with tile size defined as the product of its channel, width and height, larger numbers depict larger tiles. A tile interrupted by a power failure must be re-executed, adding redo latency. Under weak power, smaller tiles shorten the atomic section, reducing the redo latency but execution latency increases due to more frequent NVM accesses. Larger tiles reduce NVM accesses but incur a higher redo penalty since they require a longer uninterrupted active window. A tile configuration may become infeasible as the harvested power decreases, shown in right-most tile at $3$~mW. To minimize overall latency, the suitable configuration should adapt to the runtime energy condition.

Selecting the configuration at runtime is challenging because harvested energy changes over time. An inverted residual block can have up to $C_k \times H_k \times W_k$ tile configurations, and directly evaluating their intermittent execution latency requires repeatedly processing the active-window distribution. Such a search is costly on resource-constrained microcontrollers. Therefore, runtime adaptation requires a lightweight selection mechanism.

In this work, we propose EATS (Energy-Aware Tile Selection) for depth-first intermittent inference. EATS adapts the tile configuration to the observed active-window distribution using low-overhead runtime selection and residual-time aware admission control. Our main contributions are as follows:

\begin{itemize}
	\item We model expected tile latency under intermittent power, including NVM and redo costs, and derive its feasibility condition.
	\item We develop an optimality-preserving offline reduction for integer-only runtime tile selection.
	\item We integrate per-tile admission control that needs no voltage monitoring, avoiding energy spent on tiles that cannot complete.
	\item We implement EATS on a real energy-harvesting platform to demonstrate its practicality.
\end{itemize}


\vspace{-0.5em}
\section{System Model}
\label{sec:System Model}
\begin{figure}[t]
\centering
\includegraphics[width=0.48\textwidth]{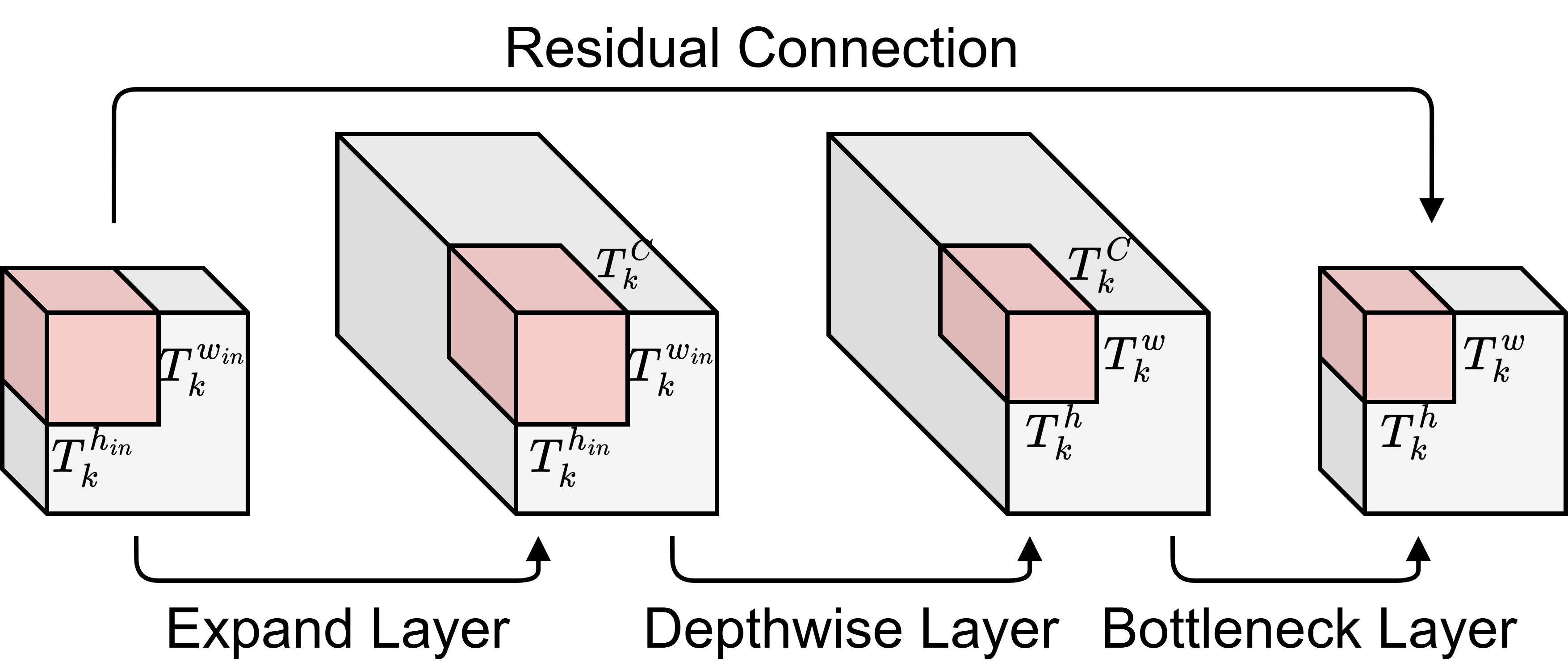}
\caption{Example of tiling}
\label{fig:research_motivation2}
\vspace{-12pt}
\end{figure}

The model $\mathcal{M}$ consists of $K$ inverted residual blocks. The $k$th block has dimensions $(C_k, H_k, W_k)$, with $C_k$ intermediate channels produced by input channel times an expansion ratio, and $H_k$ and $W_k$ are the spatial dimensions of the output feature map (OFM). The $k$th block is divided into tiles and executed in a depth-first manner as shown in Fig.~\ref{fig:research_motivation2}. Let $T_k = (T^c_k, T^h_k, T^w_k)$ denote a tile configuration, where $0 < T^c_k \leq C_k$ is the intermediate channel size of a tile, and $0 < T^h_k \leq H_k$ and $0 < T^w_k \leq W_k$ are its spatial dimensions. Let $\mathcal{T}_k$ denote the set of all valid tile configurations for block $k$, where $T_k \in \mathcal{T}_k$. The number of tiles executed under configuration $T_k$ is denoted by $N_k(T_k)$ and is given by
\begin{equation}
	\label{eq:number tiles}
	\begin{split}
		N_k(T_k) =
		\left\lceil \frac{C_k}{T^c_k} \right\rceil
		\times
		\left\lceil \frac{H_k}{T^h_k} \right\rceil
		\times
		\left\lceil \frac{W_k}{T^w_k} \right\rceil .
	\end{split}
\end{equation}

The execution latency of one tile under configuration $T_k$ is denoted by $L_k(T_k)$. It includes the computation time and the NVM access time for the corresponding IFMs, weights, and accumulated OFMs. Since $L_k(T_k)$ depends on the hardware platform and the inference engine, we do not assume a specific latency model. EATS only requires $L_k(T_k)$ as an input and can use any latency model provided by the underlying system.

To model intermittent execution, we represent the runtime energy condition using the history of active windows,
$E = \{e_{1}, e_{2}, \dots, e_{S}\}$,
where $e_h$ is the duration of the $h$th recorded active window. Each $e_h$ is a discrete value between $t_{\min}$ and $t_{\max}$ and represents the continuous execution time, measured in discrete time slots, before a power failure. The history length $S$ is user-configurable.

Given $E$, let $t$ denote a possible active-window duration and $q_t$ its occurrence count. The probability mass function (PMF) $f(t)$ and cumulative distribution function (CDF) $F(t)$ are defined as
\begin{equation}
	\label{eq:pmf}
	f(t) = \frac{q_{t}}{S},
\end{equation}
\begin{equation}
	\label{eq:cdf}
	F(t) =
	\sum_{x=0}^{t}
	\frac{q_{x}}{S}.
\end{equation}

\section{EATS: Energy-aware Tile Selection}
\label{sec:Methodology}

To support depth-first intermittent neural network inference on energy-harvesting devices, we introduce EATS (Energy-Aware Tile Selection). During the offline stage, EATS evaluates tile configurations using the proposed latency model and reduces the search space. At runtime, the intermittent node maintains only the reduced configuration set and selects a suitable tile configuration according to the current energy condition with low overhead.

\vspace{-0.5em}
\subsection{Expected Latency under Intermittent Execution}
\label{sec:EATS Latency}

Unlike battery-powered devices, the execution latency of the neural network under intermittent power depends on when a power failure occurs, which determines both the checkpoint traffic and the amount of work that must be redone after a failure. EATS models the active window as a random variable based on the recorded history and includes the resulting redo cost in the expected latency.

For a tile configuration $T_k$, we extend the ideal execution latency $L_k(T_k)$ to $\tilde{L}_{k}(T_k,E)$, which denotes the expected latency of executing one tile under energy condition $E$. As formulated in Equation~\eqref{eq:IL}, the tile completes without interruption with probability $P(t\geq L_k(T_k))$. Otherwise, if $t < L_k(T_k)$, the interruption discards the elapsed progress and requires a redo. Rearranging the recursive form gives the ideal execution latency plus the redo latency $\rho_{k}(T_k, E)$:
\begin{equation}
	\label{eq:IL}
	\begin{split}
		\tilde{L}_{k}(T_k, E) &= L_k(T_k) \times P(t \geq L_k(T_k)) \\
		& \quad + \sum_{t=0}^{L_k(T_k)-1} f(t) \times (t + \tilde{L}_{k}(T_k, E)) \\
		&= L_k(T_k) + \frac{\sum_{t=0}^{L_k(T_k)-1} f(t) \times t}{1-F(L_k(T_k)-1)} \\
		&= L_k(T_k) + \rho_{k}(T_k, E).
	\end{split}
\end{equation}

Writing the redo cost as $\tilde{L}_{k}(T_k,E)$ assumes that the active time available to the redo is drawn from the same distribution as the interrupted attempt, and independently of it. Equation~\eqref{eq:IL} has a finite solution only when $1-F(L_k(T_k)-1)>0$. If this condition is not satisfied, the recorded active windows never allow the tile to complete, and every execution attempt is interrupted. We therefore define the feasible set as
$\Omega_{k}(E)=\{T_k \in \mathcal{T}_k \mid F(L_k(T_k)-1)<1\}$.
Because $\Omega_{k}(E)$ depends on the runtime energy condition $E$, it cannot be determined statically at design time.

Given $T_k$, block $k$ is divided into $N_k(T_k)$ tiles, and each tile has an expected latency of $\tilde{L}_{k}(T_k, E)$. The expected latency of executing the entire block is therefore defined as $\tilde{L}^{B}_{k}(T_k, E)$:
\begin{equation}
	\label{eq:IL_BLOCK}
	\begin{split}
		\tilde{L}^{B}_{k}(T_k, E) = N_k(T_k) \times \tilde{L}_{k}(T_k, E).
	\end{split}
\end{equation}

\subsection{Structure of the Configuration Space}
\label{sec:EATS Structure}

Our goal is to find, at runtime, a tile configuration $T_k$ that minimizes the expected block latency $\tilde{L}^{B}_{k}(T_k,E)$. An exhaustive runtime search is too costly for a microcontroller: the number of valid tile configurations is $|\mathcal{T}_k|=C_k \times H_k \times W_k$, and evaluating $\tilde{L}^{B}_{k}(T_k,E)$ for one configuration takes $O(L_k(T_k))$ time. By Equations~\eqref{eq:IL} and~\eqref{eq:IL_BLOCK}, however, $\tilde{L}^{B}_{k}(T_k,E)$ is determined by the pair $(N_k(T_k), L_k(T_k))$. Configurations sharing the same $N_k(T_k)$ therefore differ only in $L_k(T_k)$, and among them only the one with the smallest $L_k(T_k)$ needs to be retained. Lemma~\ref{lem:prune} shows that the resulting reduced set preserves the optimal configuration for every energy condition $E$.

\begin{lemma}
	\label{lem:prune}
	Let $\mathcal{N}_k=\{N_k(T_k) \mid T_k \in \mathcal{T}_k\}$, and let $\mathcal{T}'_k$ contain, for each $n \in \mathcal{N}_k$, one configuration attaining $\min\{L_k(T_k) \mid N_k(T_k)=n\}$.
	Then, for every energy condition $E$,
	\[
	\min_{T_k \in \mathcal{T}'_k \cap\, \Omega_{k}(E)} \tilde{L}^{B}_{k}(T_k,E)
	= \min_{T_k \in \mathcal{T}_k \cap\, \Omega_{k}(E)} \tilde{L}^{B}_{k}(T_k,E).
	\]
\end{lemma}

\begin{IEEEproof}
	We first show that $\tilde{L}_{k}(T_k,E)$ increases with $L_k(T_k)$ for a fixed $E$.
	Let $L=L_k(T_k)$, $A(L)=\sum_{t=0}^{L-1}f(t)t$, and
	$\Phi(L)=1-F(L-1)$. Since $A(L)$ is non-decreasing and
	$\Phi(L)$ is positive and non-increasing, $\rho_{k}(T_k,E)=A(L)/\Phi(L)$
	is non-decreasing; hence $\tilde{L}_{k}(T_k,E)=L+\rho_{k}(T_k,E)$ increases
	with $L$. For fixed $N_k(T_k)=n$, minimizing
	$\tilde{L}^{B}_{k}(T_k,E)=n\,\tilde{L}_{k}(T_k,E)$ therefore
	reduces to minimizing $L_k(T_k)$. Since $\mathcal{T}'_k$
	retains such a configuration for every $n$, the minima are equal.
\end{IEEEproof}

Per the above discussion, EATS keeps only the configuration with the smallest $L_k(T_k)$ for each distinct $N_k(T_k)$, forming the reduced set $\mathcal{T}'_k$. Since both $L_k(T_k)$ and $N_k(T_k)$ are independent of the runtime energy condition, this reduction can be performed offline.

\vspace{-2em}
\subsection{Offline Reduction and Integer-Only Runtime Selection}
\label{sec:EATS Reduction}
The reduction in Section~\ref{sec:EATS Structure} depends only on keeping the minimum latency and its corresponding tile configuration for each distinct $N_k$. This is performed offline in one pass over $\mathcal{T}_k$, with a cost of $O(|\mathcal{T}_k|)$. Only the retained entries are stored on the node, and $|\mathcal{T}'_k| = |\mathcal{N}_k|$. The remaining runtime cost comes from evaluating the redo latency $\rho_k(T_k,E)$, which involves a summation and a division. To reduce this cost on a resource-limited microcontroller, EATS rewrites the computation using integer counters and lookup tables in this section.

Directly computing $\rho_{k}(T_k, E)$ requires summation and floating-point division involving $f(t)$ and $F(t)$. Equation~\eqref{eq:Redo_Int} rewrites this computation using the occurrence counts $q_t$ and the history length $S$. Integer division is used at runtime, which introduces a small approximation compared with floating-point division. For a fixed energy condition $E$, the cumulative sums of $q_t$ also do not need to be recomputed for every tile configuration. EATS therefore maintains two lookup tables, $\text{LUT}_{\text{times}}$ and $\text{LUT}_{\text{counts}}$.

Both tables are indexed by active time and contain $t_{\max}$ entries. With these tables, evaluating $\rho_k$ takes constant time for each candidate. The runtime selection cost is therefore reduced from $O(|\mathcal{T}_k| \times \max_{T_k \in \mathcal{T}_k} L_k(T_k))$ to $O(|\mathcal{T}'_k|)$ integer operations.

\begin{equation}
	\label{eq:Redo_Int}
	\begin{split}
		\rho_{k}(T_k, E)
		&= \frac{\sum_{t=0}^{L_k(T_k)-1} f(t) \times t}{1-F(L_k(T_k)-1)} \\
		&= \frac{\sum_{t=0}^{L_k(T_k)-1} q_{t} \times t}{S-\sum_{x=0}^{L_k(T_k)-1} q_{x}} \\
		&\simeq \frac{\text{LUT}_{\text{times}}(L_k(T_k))}{S-\text{LUT}_{\text{counts}}(L_k(T_k))} .
	\end{split}
\end{equation}

\subsection{Runtime Integration and Admission Control}
\label{sec:EATS Runtime Integration}

A configuration selected from the historical active-window distribution may still be interrupted when a tile starts near the end of a power cycle. To avoid such unnecessary interruption and redo, EATS uses admission control to check the estimated remaining active time before starting each tile. The system maintains an estimate of the remaining active time, $\tau_{\text{rem}}$, which is set to the average active window in $E$. Before executing a tile, if $\tau_{\text{rem}} < L_k(T_k)$, the system defers the tile and returns to the charging state.

Upon system boot, the checkpoint is loaded into RAM, including the previous execution state, i.e., the loop index, selected configuration, and active window. The system then updates $E$ with the last recorded active time and resumes inference. With no recorded window, EATS starts from a system-configured default until $S$ windows are recorded. At the beginning of each block, the lookup tables $\text{LUT}_{\text{times}}$ and $\text{LUT}_{\text{counts}}$ are initialized, and all configurations in $\mathcal{T}'_k$ are evaluated to select the $T_k$ that minimizes the expected block latency $\tilde{L}^{B}_{k}(T_k,E)$. 
Declining harvested power shortens the recorded active windows, so
$\tau_{\text{rem}}$ may fall below $L_k(T_k)$ already at system boot.
The tile is then deferred for the entire cycle, and the deferral repeats without progress. 
After $D$ consecutive deferrals, EATS reselects within $\mathcal{T}'_k$ among the configurations that admission control still admits at boot, or the one with the smallest $L_k(T_k)$ if none qualifies.


\begin{figure*}[t]
	\centering
	\captionsetup[subfigure]{skip=3pt}
	\subcaptionbox{Experimental platform}{%
		\includegraphics[height=0.28\columnwidth,margin=0pt 0.01\columnwidth]{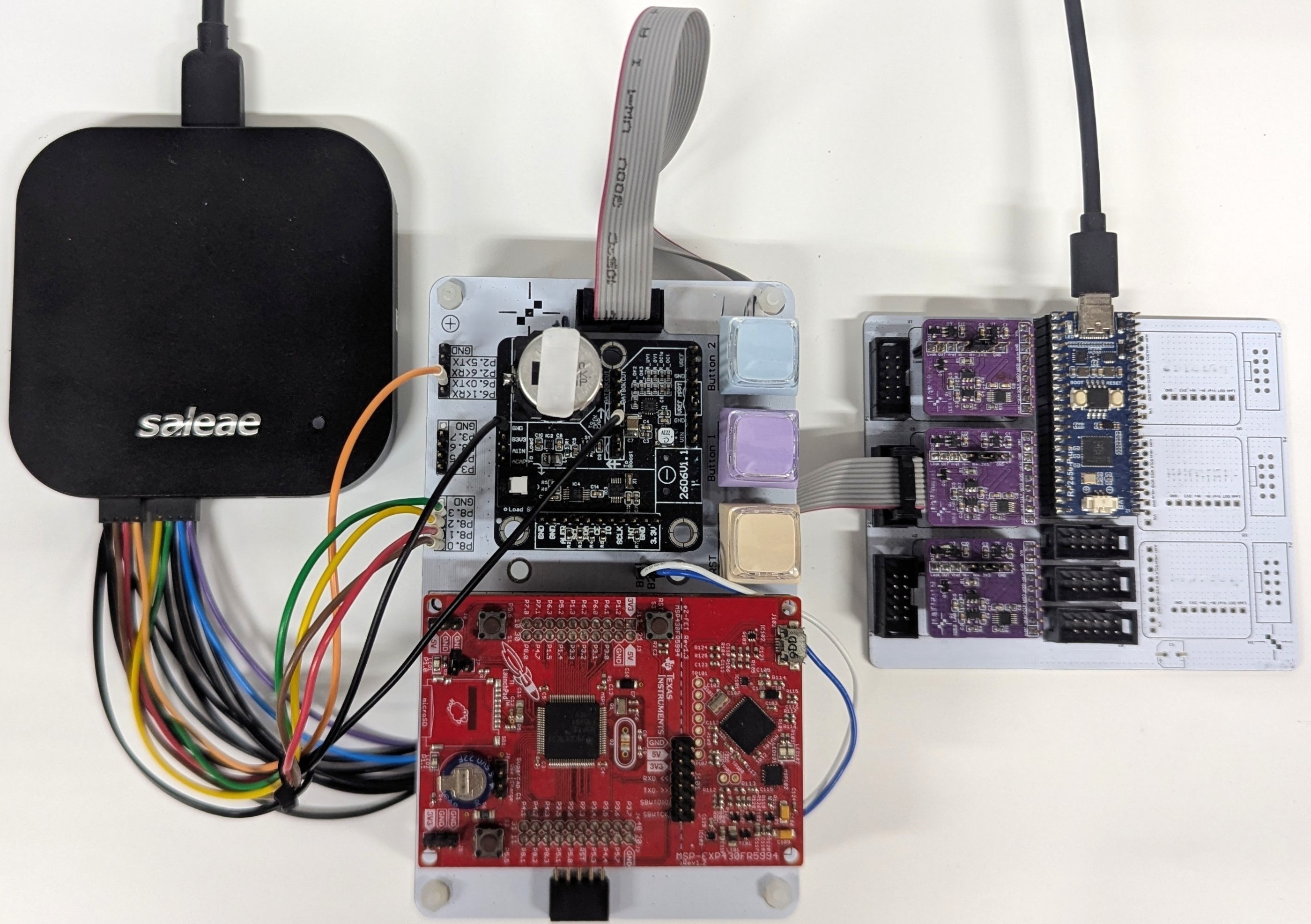}%
	}\hfill
	\subcaptionbox{Latency breakdown under $5$~mW harvested power}{%
		\includegraphics[height=0.3\columnwidth]{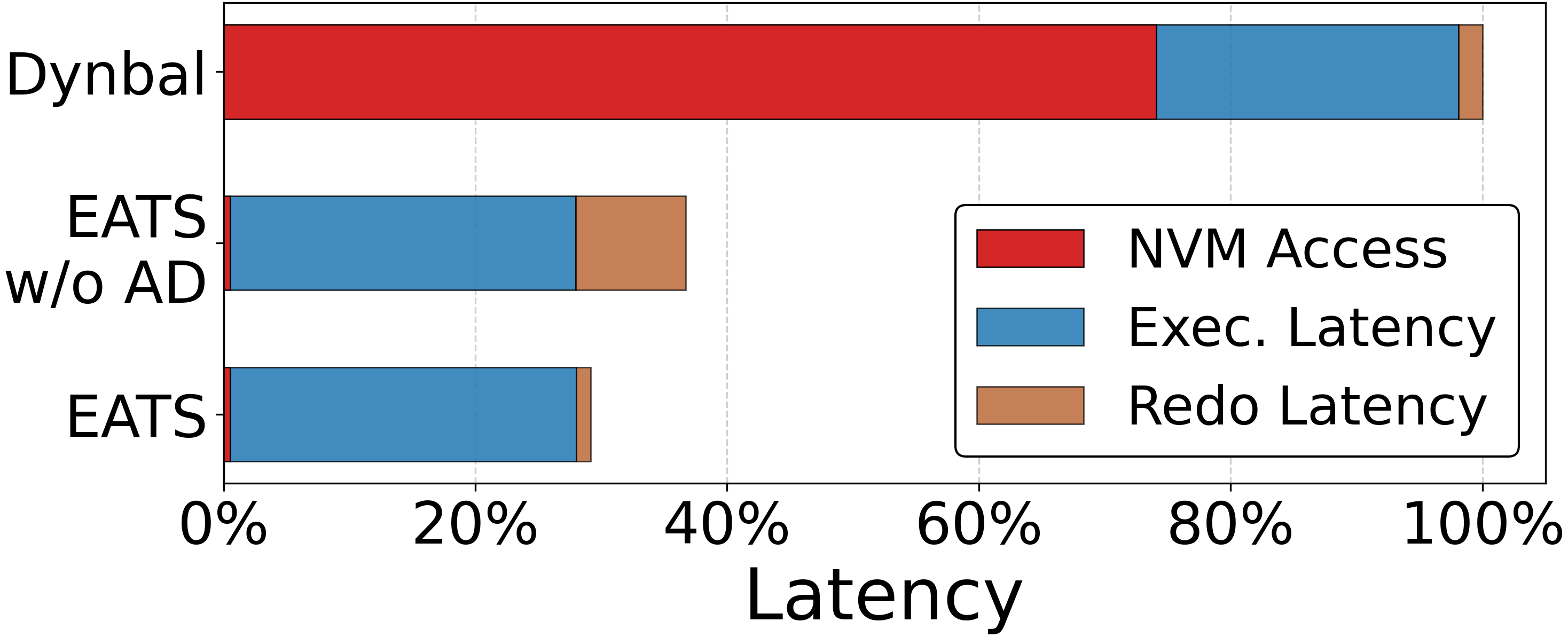}%
	}\hfill
	\subcaptionbox{Tile-size selection under dynamic harvested power}{%
		\includegraphics[height=0.3\columnwidth]{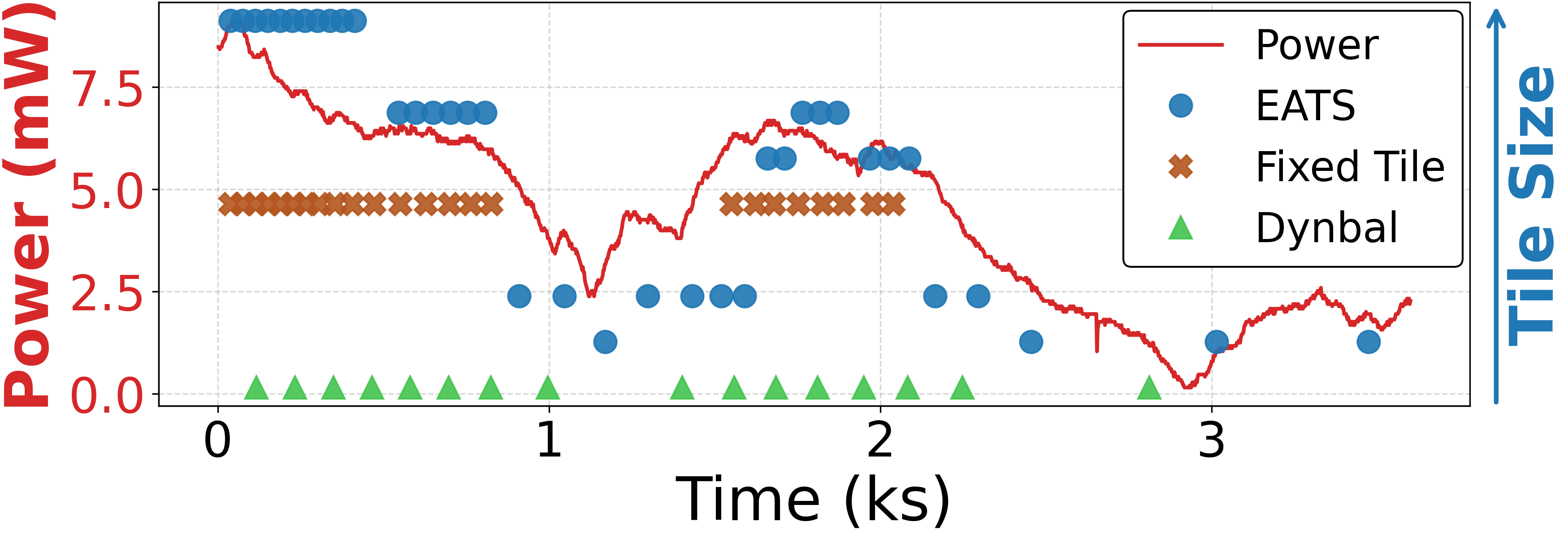}%
	}
	\caption{Experimental platform and results}
	 \label{EATS_result}
	\vspace{-1.25em}
\end{figure*}

\vspace{-0.5em}
\section{Evaluation}
\label{sec:EATExperimentalS}

\subsection{Evaluation Setup}

Fig.~\ref{EATS_result}(a) shows the experimental platform. EATS is implemented on an MSP430FR5994 with $256$~KB internal FRAM and $1$MB external FRAM (CY15B108QN). The MCU runs at $8$~MHz, and the FRAM access speed is $1$~MHz. The energy-harvesting circuit uses a BQ25504, a $4700~\mu$F capacitor, and a DC-DC converter. To ensure that all methods are evaluated under the same conditions, we use a custom power supply to replay the same ultra-low-current trace for each method~\cite{Ekho}.

We evaluate a MobileNetV2 block of $(96,28,28)$ and expansion ratio of $6$. EATS uses $S=10$ and $\Delta t=15~ms$. We compare EATS with and without admission control against a static tile configuration selected based on the average energy condition and the state-of-the-art DynBal~\cite{DynBal}, which dynamically adjusts each layer's tile size and loop order to balance data reuse and data refetch.


\vspace{-0.75em}
\subsection{Evaluation Results}

\begin{table}[!b]
	\vspace{-8pt} 
	\centering
	\caption{Runtime distribution}
	\label{tab:runtime_overhead}
	\resizebox{\columnwidth}{!}{%
		\begin{tabular}{lrrrr}
			\toprule
			\multirow{2}{*}{Approach} & \multicolumn{4}{c}{Runtime Distribution (\%)} \\
			\cmidrule(lr){2-5}
			 & Effective Exec. & Re-execution & Algorithm & Others \\
			\midrule
			Fixed-tile      & 57.0 & 42.5 & 0.0 & 0.5 \\
			EATS without AD & 76.6 & 20.5 & 2.2 & 0.7 \\
			EATS            & 89.8 & 6.6 & 2.6 & 1.0 \\
			\bottomrule
		\end{tabular}%
	}
\end{table}

We evaluate the latency breakdown of each method under $5$~mW constant power, here the tile configuration is fixed to isolate the effects of depth-first inference and admission control. As shown in Fig. \ref{EATS_result}(b), EATS has the lowest latency, followed by EATS without admission control (AD) and then DynBal. EATS without admission control reduces the NVM-access share from 74.1\% for DynBal where it mainly balances data re-fetching and re-use to 1.5\%, while increasing the redo share from 1.9\% to 23.8\%. Admission control lowers EATS’s redo share to 3.8\%. At a lower power of $3$~mW, the corresponding NVM shares are 69.9\% and 3.9\%, and redo shares are 1.1\% and 28.5\%; admission control lowers the latter to 8.7\%, showing EATS adaptability at severe power conditions. All shares use each method’s total latency.
	
Next, we apply a one-hour energy trace with power levels ranging from $0.5$~mW to $9$~mW to evaluate energy-aware tile selection under dynamic energy conditions. As shown in Fig.~\ref{EATS_result}(c), the markers indicate inference completion times and the tile sizes selected afterward where tile size is not applicable to DynBal. When the available power is high, EATS selects larger tiles and gradually reduces the tile size as the available energy decreases. During low-power periods, such as at $t = 1200$ s and $t = 3000$ s, EATS selects the smallest tile size so that one tile can complete within a power cycle. In contrast, the fixed-tile approach completes no inference because its active time is shorter than the execution time of a single tile. The interrupted tile is therefore repeatedly re-executed after each power-on. This corresponds to the infeasible case discussed in Section~\ref{sec:Introduction}: the fixed configuration cannot make progress, while EATS selects a configuration that can complete. DynBal can still accumulate progress under low-power conditions, but the NVM access overhead of the expanded layer limits the number of completed inferences. Overall, EATS improves inference throughput by $33\%$ over the fixed-tile approach and by $100\%$ over DynBal.


Table~\ref{tab:runtime_overhead} summarizes the runtime distribution of completed inferences over the one-hour trace. Effective execution is the time spent on successfully completed atomic tiles, while re-execution is the time wasted on tiles interrupted by power failures. The algorithmic overhead of EATS includes tile selection and checkpointing. Each row is normalized to the total runtime of the corresponding approach; the total runtimes of EATS without and with admission control (AD) are $86.7\%$ and $93.2\%$ of that of the fixed-tile baseline, respectively. The fixed-tile baseline incurs substantial re-execution overhead under varying energy conditions. Through runtime tile adaptation, EATS without AD reduces the re-execution share from $42.5\%$ to $20.5\%$. With AD, EATS further reduces it to $6.6\%$ by deferring tiles that the remaining active time cannot accommodate. The algorithmic overhead of EATS accounts for only $2.6\%$ of its runtime.


\vspace{-0.75em}
\section{Conclusion}
\label{sec:Conclusion}
In this work, we study tile configuration selection for intermittent
inference under varying energy conditions. We show
that a static tile configuration can become infeasible under
weak harvested power and prevent inference from making
progress. We propose EATS, which selects tile configurations
according to the current energy condition using a latency
model and search-space reduction with low runtime overhead.
Experiments on an MSP430FR5994-based energy-harvesting
platform show that EATS maintains inference progress under
weak power and reduces inference latency compared with
existing tiling approaches.

\vspace{-1em}
\bibliographystyle{ieeetr}
\bibliography{Reference}
\end{document}